\documentclass[fleqn,usenatbib]{mnras}

\usepackage{newtxtext,newtxmath}
\usepackage{amsmath}
\usepackage{color}
\usepackage{epsfig}
\usepackage{float}
\usepackage{graphicx}
\usepackage{morefloats}
\usepackage{natbib}
\usepackage{multirow}
\usepackage{ulem}
\usepackage{CJK}

\usepackage[T1]{fontenc}

\DeclareRobustCommand{\VAN}[3]{#2}
\let\VANthebibliography\thebibliography
\def\thebibliography{\DeclareRobustCommand{\VAN}[3]{##3}\VANthebibliography}

\usepackage{url}	

\newcommand{\plotone}[1]{\resizebox{0.95\hsize}{!}{\includegraphics{#1}}}
\newcommand{\plottwo}[2]{\resizebox{0.95\hsize}{!}{\includegraphics{#1}\hspace{.5cm}\includegraphics{#2}}}

\newcommand{\kms}{~\rm kms^{-1}}
\newcommand{\Msun}{{~\rm M_\odot}}
\newcommand{\Msunh}{{~\rm h^{-1}~M_\odot}}

\newcommand{\kpc}{~\rm kpc}

\newcommand{\eagle}{\textsc{eagle}}
\newcommand{\eaglerecal}{\textsc{eagle recal}}

\newcommand{\auriga}{\textsc{auriga}}

\newcommand{\magpie}{\textsc{magpie}}
\newcommand{\mrgas}{\textsc{L4\_{GAS}}}
\newcommand{\hrgas}{\textsc{L3\_{GAS}}}
\newcommand{\mrdmo}{\textsc{L4\_{DMO}}}
\newcommand{\hrdmo}{\textsc{L3\_{DMO}}}
\newcommand{\galform}{\textsc{galform}}

\newcommand{\lcdm}{$\Lambda$CDM}

\newcommand{\refsec}[1]{Section~\ref{#1}}
\newcommand{\reftab}[1]{Table~\ref{#1}}
\newcommand{\reffig}[1]{Fig.~\ref{#1}}
\newcommand{\gkai}[1]{\begin{CJK*}{UTF8}{gkai}\raisebox{.1em}{(}#1\raisebox{.1em}{)}\end{CJK*}}

\title[Magpie project]{The Magpie project: simulating the faintest satellite galaxies around the Milky Way with hydrodynamical and semi-analytical methods}

\author[S. Shao et al.]{
\parbox{\textwidth}{
    \mbox{Shi Shao \gkai{邵实},$^{1,2,3,4}$}\thanks{E-mail: shaoshi@nao.cas.cn}
    \mbox{Carlos S. Frenk,$^{3}$}
    \mbox{Yizhou Liu,$^{5}$}
    \mbox{Qi Guo,$^{5}$}
    \mbox{Jingkun Zhao,$^{1,2}$}
    \mbox{Xiang-Xiang Xue,$^{1,2}$}
    \mbox{Jie Wang,$^{2,4}$}
    \mbox{Liang Gao$^{5}$}
    and \mbox{Gang Zhao$^{1,2}$}
\vspace{.20cm}}\\
$^{1}$ Institute of Astronomy and Physics, Inner Mongolia University, Hohhot 010021, People's Republic of China\\
$^{2}$ National Astronomical Observatories, Chinese Academy of Sciences, Beijing 100012, People's Republic of China\\
$^{3}$ Institute for Computational Cosmology, Department of Physics, Durham University, South Road, Durham DH1 3LE, UK\\
$^{4}$ School of Astronomy and Space Science, University of Chinese Academy of Sciences, 19A Yuquan Road, Beijing 100049, People's Republic of China\\
$^{5}$ School of Physics and Astronomy, Beijing Normal University, Beijing 100875, People's Republic of China
}
\date{Accepted XXX. Received YYY; in original form ZZZ}

\pubyear{2026}

\begin{document}
\label{firstpage}
\pagerange{\pageref{firstpage}--\pageref{lastpage}}
\maketitle

\begin{abstract} We introduce the MilkyWay-Alike Galaxies' Population Inventory and Environment (\magpie{}) project, a suite of high-resolution hydrodynamical zoom-in simulations of Milky Way analogues. We investigate the properties and dynamics of their satellite galaxies, combining the simulations with a semi-analytic galaxy formation model (\galform{}) applied to their dark matter haloes. We focus on the stellar mass function and spatial distribution of satellites. Using \galform{} we trace the orbital evolution of orphan galaxies (galaxies that have lost their subhaloes for physical or numerical reasons) after their subhaloes have been disrupted.  In the hydrodynamical simulations the number of satellites converges well with resolution and, in the converged range, $M_\star > 10^5 \Msun$, it agrees remarkably well with the \galform{} stellar mass function and with the Milky Way data. The inclusion of orphans extends the mass function down to $M_\star > 100 \Msun$. The predicted total number of satellites agrees with that inferred for the Milky Way and the shape of the predicted stellar mass function is similar to that of the Milky Way. The radial distribution of satellites reflects the accretion history of the host halo, but the satellites end up being more concentrated towards the centre than the overall mass distribution as a result of dynamical processes and tidal interactions. The fraction of orphan satellites increases towards the centre where orphans become dominant. The radial distribution (including orphans) agrees remarkably well with the inferred distribution for the Milky Way. This work highlights the utility of using a semi-analytic model to mitigate the limitations of even the highest-resolution hydrodynamical simulations for studies of faint satellite galaxies. 
 \end{abstract}



\section{Introduction}
The $\Lambda$CDM cosmological model, the prevailing framework for understanding the universe, posits that dark matter haloes, the gravitational scaffolding upon which galaxies form, grow hierarchically. This growth occurs through the accretion of smaller dark matter haloes, a process described in detail in numerous studies \citep[e.g.][]{Frenk_85, Springel_08}. Some of these smaller accreted haloes manage to survive the merging process and persist as satellite galaxies orbiting within the larger halo of a more massive central galaxy, such as our own Milky Way.

Currently, approximately 70 satellite galaxies have been observationally confirmed orbiting the Milky Way \citep[e.g.,][]{Pace_24}. However, this number is likely an underestimation of the true satellite population. After carefully accounting for various observational biases and limitations that make it difficult to detect all satellite galaxies, particularly the faintest and most distant ones, it is estimated that the total number of Milky Way satellites down to an absolute magnitude of $M_{\rm V} = 0$ is closer to ${\sim}120$ \citep{Newton_18}. The vast majority of these undiscovered satellites are expected to be faint and located at considerable distances from the Milky Way, making their detection a significant challenge for current observational capabilities.

Achieving a comprehensive understanding of the formation and evolution of these faint satellite galaxies relies heavily on the insights provided by cosmological simulations. These simulations attempt to model the complex gravitational and hydrodynamical processes that govern the formation of galaxies and their environments. Most state-of-the-art hydrodynamic simulations, which incorporate both dark matter and gas physics, typically achieve a gas mass resolution of ${\sim}10^4\Msun$. This means that they can resolve gas clumps with masses about $10\times$ larger than this limit. A notable exception is the \auriga{} \textsc{level 2} simulation, which boasts a significantly higher gas resolution of $800\Msun$ \citep{Grand_21}, allowing for a more detailed treatment of gas physics within simulated galaxies.

Despite the impressive capabilities of these simulations, even the higher resolution offered by \auriga{} \textsc{level 2} is insufficient to fully resolve the faintest satellite galaxies and their associated dark matter subhaloes. Subhaloes, the dark matter haloes within larger haloes that host satellite galaxies, can be numerically disrupted before the baryonic processes that lead to galaxy formation within those subhaloes can be adequately resolved. This limitation, which has been recognised for a considerable time, can be mitigated by applying semi-analytic techniques \citep[e.g.][]{Cole_00} whereby analytic models of the physics of galaxy formation are applied to haloes in the simulations. Furthermore, this limitation has also led to the development of the concept of Type-II or ``orphan'' galaxies \citep{Guo_11}. These represent systems whose dark matter subhaloes have fallen below the detection threshold of a subhalo finder such as the commonly used \textsc{subfind} algorithm \citep{Springel_05b}. Orphan galaxies play a crucial role in our understanding of the faint satellite galaxy population, as many of the faintest satellites are expected to reside in these disrupted subhaloes, a point that we will demonstrate in detail in this paper.

Semi-analytic models are typically implemented in dark matter-only (DMO) simulations \citep{Guo_11, Springel_05a}. These simulations only include dark matter and neglect the effects of baryonic matter, i.e.  gas and stars. This approach has the significant drawback of neglecting the impact of baryonic processes on the formation and evolution of haloes. Baryonic effects are important for at least two key reasons. First, baryonic processes, such as star formation and feedback from supernovae and active galactic nuclei, can significantly alter the mass distribution within haloes and subhaloes. This alteration of the mass distribution in turn affects the orbital history of the satellite galaxies, which are subject to different tidal forces as they orbit within the host halo. Second, the presence of a central galaxy in hydrodynamic simulations, with its associated baryonic matter, enhances the gravitational potential and thus increases subhalo destruction through tidal stripping and tidal shocking. Indeed, \citet{Richings_21} found that subhalo destruction is significantly more pronounced in hydrodynamical simulations than in DMO simulations. Their study showed that roughly half of the subhaloes that are destroyed in hydrodynamical simulations survive in the DMO case, highlighting the significant impact of baryonic processes on subhalo survival.

This enhanced destruction primarily affects the resolved subhaloes that are directly tracked within the simulation. Orphan galaxies, on the other hand, are treated using approximations within semi-analytic models which typically do not directly account for the enhanced gravitational potential produced by the central galaxy. As a result, orphan galaxies are effectively unaffected by the enhanced destruction process that is seen in hydrodynamic simulations, potentially leading to an overestimation of their abundance \citep{Santos-Santos_25}.

Here we present the \magpie{} project (which stands for MilkyWay-Alike Galaxies' Population Inventory and Environment). \magpie{} consists of a suite of cosmological, hydrodynamical zoom-in simulations of Milky Way-analogue haloes in a standard $\Lambda$ cold dark matter universe. In this paper, we adopt a hybrid approach that combines these simulations with the \galform{} semi-analytic model to analyse the population of satellite galaxies. Our objective is to provide more precise estimates of the abundance and spatial distribution of faint satellite galaxies in analogues of the Milky Way, thereby deepening our understanding of their significance in the formation and evolution of galaxies.

\section{Techniques}
In this section we describe the numerical techniques used in this work. We describe our zoom-in hydrodynamical simulations in Sections~\ref{sec:sample} and~\ref{sec:sims}, the semi-analytic model, \galform{}, which is used to populate dark matter haloes with galaxies in \refsec{sec:galform}, and the approach we adopted to account for the destruction of orphan satellite galaxies in \refsec{sec:method_des}.

\subsection{Sample selection}
\label{sec:sample} 


\begin{figure*}
    \centering
    \includegraphics[width=.82\linewidth]{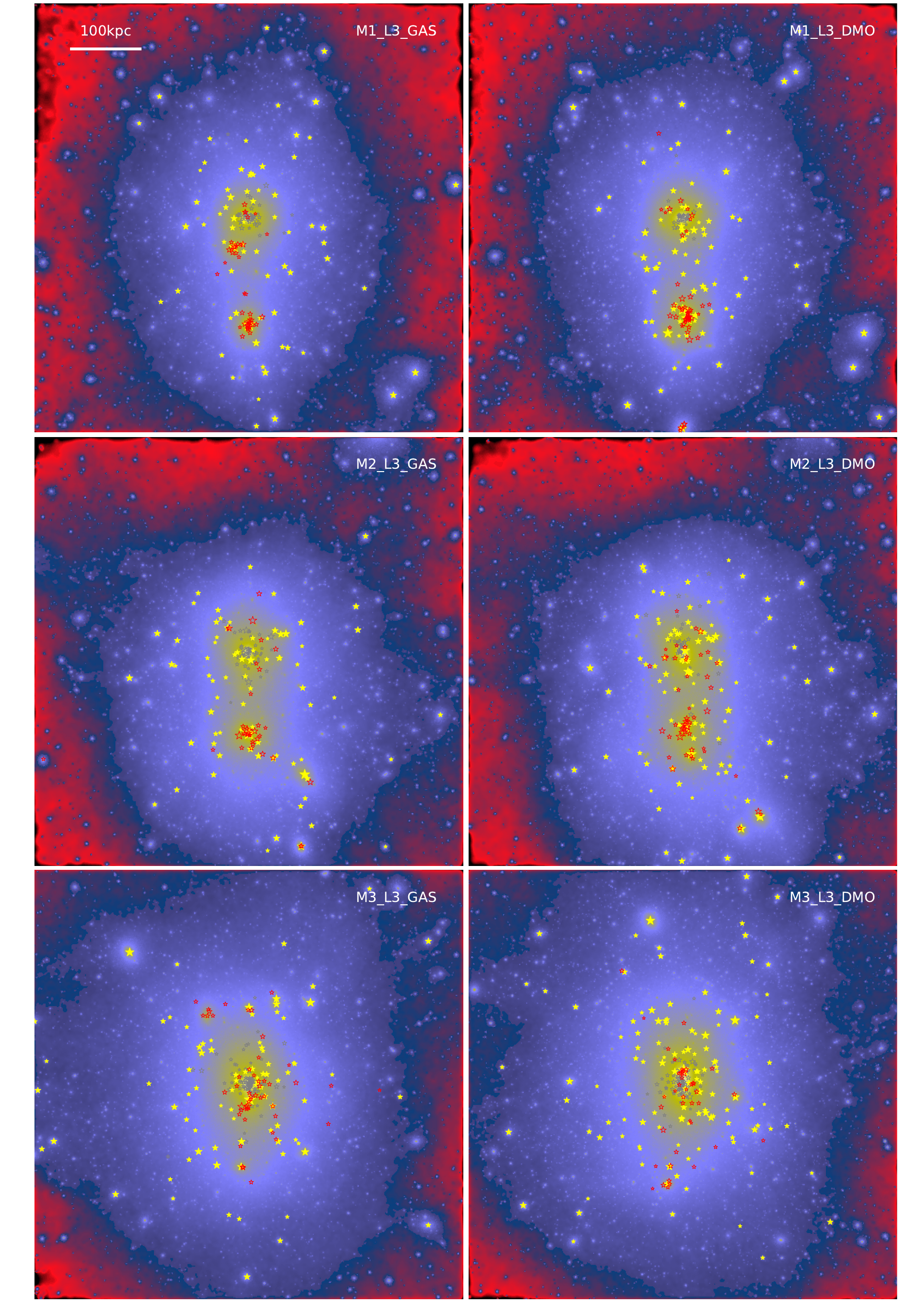}
\caption{Visualisation of the dark matter (DM) and satellite galaxy distributions within a cube 600 \kpc\ on a side, centred on the gravitational potential centre of the haloes in the \magpie{} simulations. Each row corresponds to individual haloes, with the left column displaying the hydrodynamical runs and the right column the dark matter-only (DMO) runs. The haloes are oriented such that their minor axes point to the right. Satellite galaxies, calculated with \galform{}, are indicated with symbols whose size scales with stellar mass. Yellow solid triangles indicate satellite galaxies associated with surviving subhaloes at $z=0$; open triangles correspond to orphan satellite galaxies: red open triangles show surviving orphan satellite galaxies, while grey open triangles represent orphan satellite galaxies destroyed by tides as described in~\refsec{sec:method_des}.}
    \label{fig:sims}
\end{figure*}

We make use of a suite of zoom-in hydrodynamical cosmological simulations from the  \magpie{} project. These are a set of MW-like haloes that were selected from the main hydrodynamical simulation (labelled {Ref-L{\small 0100}N{\small 1504}}) performed as part of the \eagle{} project \citep{Schaye_15,Crain_15}. The sample was obtained by selecting central galaxies that most closely  resemble our galaxy and its classical satellite population, that is:
\begin{itemize}
    \item They are hosted in haloes of mass, $M_{200}\sim10^{12}\Msun$, based on recent determinations of the MW halo mass (e.g. see \citealt{Patel_18,Deason_19,Callingham_19,Cautun_20}, and Fig.~5 in the \citealt{Wang_19} review). The halo mass is one of the main factors that determine the mass function of substructures, and thus the galaxy luminosity function \citep[e.g.][]{Wang_12,Boylan-Kolchin_10,Cautun_14a}.
    \item The central galaxies are isolated, that is, there is no halo more massive than the Milky Way's within a distance of $600\kpc$. This isolation criterion is relatively permissive; the MW would fulfil it since M31 is ${\sim}800 \kpc$ away \citep{McConnachie_12}.
    \item There are at least 11 luminous satellites within $300 \kpc$ of the central galaxy, consistent with the observed number of classical Galactic dwarf satellites. Here, luminous satellites are defined as any haloes or subhaloes with at least one associated stellar particle in the main \eagle{} simulation, corresponding to objects with stellar mass $M_\star \ge 10^6\Msun$. 
    \item At least 8 of the 11 brightest satellites have close to planar orbits, that is, their orbital poles are found within a $35^\circ$ opening angle. This is motivated by Galactic observations, where 8 of the classical dwarfs have orbital poles within an opening angle of $22^\circ$ \citep{Shao_19}.
    \item The plane in which most satellites orbit is roughly perpendicular to the stellar disc of the central galaxy, which, again, is motivated by the observed orbital distribution of MW classical dwarfs \citep[e.g.][]{Pawlowski_13,Shao_21}.
\end{itemize}
The sample selection is intended to provide close analogues to the orbital distribution of the classical dwarf galaxies of the MW and thus to help understand: i) how such a distribution could arise, and ii) what are the correlations between the galactic dynamics of bright and faint satellites \citep[see][]{Shao_21} for a more detailed description of the selection rules and the motivations behind each criterion.

After applying the selection criteria just discussed, \citet{Shao_21} identified five MW-like analogues in the main \eagle{} simulation (see their Table~2 for an overview of the properties of the  host haloes and satellite distributions of those systems). Here, we study in detail the first three of them, labelled M1, M2 and M3. While not selected for, all three systems have an LMC-like satellite, which we define as a galaxy within $300\kpc$ from the MW-analogue that has a stellar mass, $M_\star\ge10^9\Msun$.

\subsection{Simulation suite}
\label{sec:sims} 
We use the \citet[][see also \citealt{Frenk_96}]{Jenkins_13} zoom-in resimulation technique to study our MW-analogue systems. This allows us to resolve the objects of interest at very high resolution while simulating the surrounding structures only to the detail required to capture their gravitational effects on the high-resolution region. The zoom-in simulation can be thought of as layers of an onion, with the centre corresponding to the highest resolution region and each outer layer having lower and lower resolution (i.e. higher and higher DM and gas particle masses). For each system, we selected the high-resolution region as that containing all particles that lie within a $4\times R_{\rm 200}$ radial distance from the centre of the halo at $z=0$, where $R_{\rm 200}$ is the radius that encloses a mean density 200 times the critical density. We then traced back these particles to their initial conditions and identified the Lagrangian region that they occupy, which represents the Lagrangian zoom-in region populated with the highest resolution (i.e. lowest mass) particles. Outside this region, coarse-grain simulation particles are placed, with farther regions having larger and larger mass particles, which are intended to reproduce the large-scale tidal field of the parent simulation.
 
For each halo, we perform dark matter only (DMO) and smoothed particle hydrodynamics (SPH) simulations at two levels of resolution for the dark matter particles: Level 4 and Level 3. The Level-4 runs have $m_{\rm DM} \approx 5.3\times10^5\Msunh$ in the DMO simulations. For the SPH runs, the dark matter particles in the DMO initial conditions are split into equal numbers of gas particles ($m_{\rm gas}\approx8.4\times10^4\Msunh$) and counterpart DM particles ($m_{\rm DM} \approx 4.5\times10^5\Msunh$). For the Level 3 runs, the mass of the dark matter particles is decreased by a factor of 12 in the DMO runs, $m_{\rm DM} \approx 4.3\times10^4\Msunh$. For the SPH runs, we use a novel technique introduced by \citet{Richings_21} to create seven dark matter particles per gas particle in the initial conditions. This means that the ratio of gas and DM particle masses is $m_{\rm DM}/m_{\rm gas} \equiv (\Omega_{\rm m}-\Omega_{\rm b})/7\Omega_{\rm b}\approx0.77$. As a result, the SPH Level-3 runs have gas mass $m_{\rm gas}\approx7.8\times10^4\Msunh$, similar to Level-4 SPH runs, but the DM particle mass is roughly 7 times smaller, $m_{\rm DM} \approx 5.9\times10^4\Msunh$. Increasing the resolution of dark matter particles will change the innermost potential of the haloes and hence can influence the orbital history of the faint satellite galaxies. Furthermore, since gas and dark matter particles now have roughly equal mass, two-body scattering between stars and dark matter particles is reduced in the Level 3 SPH runs \citep{Ludlow_19}. Consequently, the sizes of satellite galaxies are systematically smaller in Level-3 than in Level-4 runs. The details of the simulations are summarised in \reftab{tab:simulation_details}.

The simulations were performed with a modified version of the \textsc{gadget} code \citep{Springel_05b}, which includes state-of-the-art smoothed particle hydrodynamics and \eagle{} subgrid models. The models include baryonic processes such as element-by-element gas cooling, star formation, metal production, stellar winds, and stellar and black hole feedback. The \eagle{} subgrid models were calibrated to reproduce three present-day observables: the stellar mass function, the dependence of galaxy sizes on stellar mass, and the normalisation of the relation between supermassive black hole mass and host galaxy mass. The gas mass resolution of the \magpie{} simulations is similar to that of the \eagle{} high-resolution (HR) simulation (e.g. L0025N0752). Therefore, we adopted the corresponding \eaglerecal{} subgrid model, with one exception: we use a reionisation redshift of $z_{\rm rei}=7$, instead of the \eagle{} fiducial value, $z_{\rm rei} = 11.5$; this value is chosen to be in accordance with the parameters used in \galform. The simulations assume the \textit{Planck} cosmological parameters \citep{Planck_14}: $\Omega_{\rm m}=0.307, \Omega_{\rm b}=0.04825,\Omega_\Lambda=0.693,h=0.6777,\sigma_8=0.8288$ and $n_{\rm s}=0.9611$. For a more detailed description, please see \citet{Schaye_15} and \citet{Crain_15}.

\begin{table*}
    \centering
    \caption{A summary of the three \magpie{} systems and the various simulations we have run in each case. The columns give the following quantities: 1)~simulation name; 2)~dark matter particle mass; 3)~baryonic particle mass; 4)~comoving, Plummer-equivalent gravitational softening length; 5)~number of DM particles in the  high-resolution region; 6)~number of gas particles in the high-resolution region; 7)~ virial mass of the host halo; 8)~viral radius of the host halo; 9)~stellar mass of the central galaxy
    }
    \renewcommand{\arraystretch}{1.1} 
    \begin{tabular}{ l l l l l l l l l } 
        \hline\hline
        Label & $m_{\rm DM}$ & $m_{\rm gas}$ & $\epsilon_{\rm com}$ & $N_{\rm DM}$ & $N_{\rm gas}$ & $M_{\rm 200}$ & $R_{\rm 200}$ & $M_{\star}$ \\
              & [$\Msun$]    & [$\Msun$]     & [$\kpc$]             &              &              & [$\Msun$] & [$\kpc$]  & [$\Msun$]   \\
        \hline
        M1\_L3\_GAS & $8.8\times10^4$ & $1.1\times10^5$ & 0.44 & 123,707,119 & 17,835,000 & $0.859\times10^{12}$ & 200.4 & $1.048\times10^{10}$\\
        M1\_L4\_GAS & $6.6\times10^5$ & $1.2\times10^5$ & 1.2  & 16,538,447  & 16,538,447 & $0.813\times10^{12}$ & 196.7 & $1.107\times10^{10}$\\
        M1\_L3\_DMO & $6.4\times10^4$  & - & 0.44 & 203,142,922 & - & $0.812\times10^{12}$ & 202.1 & - \\
        M1\_L4\_DMO & $7.9\times10^5$  & - & 1.2  & 16,538,447  & - & $0.883\times10^{12}$ & 202.2 & - \\
        \hline
        M2\_L3\_GAS & $7.8\times10^4$ & $1.0\times10^5$ & 0.44 & 94,423,103  & 13,616,262 & $1.054\times10^{12}$ & 214.5 & $1.321\times10^{10}$ \\
        M2\_L4\_GAS & $6.4\times10^5$ & $1.2\times10^5$ & 1.2  & 11,474,845  & 11,474,845 & $1.097\times10^{12}$ & 217.4 & $1.654\times10^{10}$ \\
        M2\_L3\_DMO & $6.3\times10^4$  & - & 0.44 & 138,517,365 & - & $1.087\times10^{12}$ & 216.7 & - \\
        M2\_L4\_DMO & $7.6\times10^5$  & - & 1.2  & 11,474,845  & - & $1.089\times10^{12}$ & 216.9 & - \\
        \hline
        M3\_L3\_GAS & $7.6\times10^4$ & $1.0\times10^5$ & 0.44 & 119,257,099  & 17,187,000 & $1.219\times10^{12}$ & 225.2 & $1.790\times10^{10}$ \\
        M3\_L4\_GAS & $6.7\times10^5$ & $1.2\times10^5$ & 1.2  & 13,599,994  & 13,599,994 & $1.362\times10^{12}$ & 233.7 & $2.447\times10^{10}$ \\
        M3\_L3\_DMO & $6.6\times10^4$  & - & 0.44 & 164,907,154 & - & $1.421\times10^{12}$ & 237.0 & - \\
        M3\_L4\_DMO & $7.9\times10^5$  & - & 1.2  & 13,599,994  & - & $1.414\times10^{12}$ & 236.6 & - \\
        \hline\hline
    \end{tabular}  
    \renewcommand{\arraystretch}{1.0}
    \label{tab:simulation_details}
\end{table*}

\subsection{Semi-analytic galaxy formation model}
\label{sec:galform}

Semi-analytic models of galaxy formation, such as \galform{}, have advantages and disadvantages relative to hydrodynamical simulations. The main disadvantage is the idealised modelling of gas physics \citep[see e.g.][]{Cole_00}, while the main advantage is computational efficiency, which allows the exploration of the parameter space of galaxy formation models. A further advantage of \galform{} is its ability to model the faintest dwarf galaxies, which lie beyond the resolution of current cosmological hydrodynamical simulations.

When implemented in the dark matter component of cosmological simulations, semi-analytic models follow the merger trees of dark matter haloes and populate them with synthetic galaxies whose properties are obtained by solving a set of differential equations that describe the conservation of mass and metals, alongside models of star formation, stellar and black hole feedback, chemical enrichment, and the stellar population evolution. (These models are not dissimilar to those used to describe ``subgrid physics'' in cosmological hydrodynamical simulations.) The effects of radiative transfer, dust obscuration, and dust emission can also be included \citep[see e.g.][]{Lacey_16}.

The free parameters of the model (six in the simplest version of \galform{}) are set so that the model matches population properties (mostly at $z=0$) such as the galaxy luminosity function in blue and red bands and the correlation between galaxy sizes and luminosities \citep[see e.g.][]{Cole_00}. (A similar methodology is often used in cosmological hydrodynamics simulations \citet{Schaye_15, Crain_15}.) 

We use the Durham semi-analytic model \galform{} to generate synthetic galaxies in our simulations. Based on the general framework introduced by \citet{White_Frenk_91}, \galform{} was first presented in \citet{Cole_94} and subsequently developed in a series of revisions \citep{Cole_00, Lacey_16, Hou_16}. Two processes modelled in \galform{} are crucial in the regime of the ultra-faint dwarf galaxies of interest in this work: reionisation and supernova feedback. Traditionally, the former process is treated by preventing cooling in haloes whose circular velocity, $V_{\rm c}<V_{\rm cut}$ at $z<z_{\rm cut}$, where $V_{\rm cut}$ and $z_{\rm cut}$ are parameters. By adjusting these two parameters the $z=0$ galaxy luminosity function can be made to agree with the faint end of the observed luminosity function, including the luminosity function of the satellite population around the Milky Way. \citet{Bose_20} adopted $V_{\rm cut}=30\kms$ and $z_{\rm cut}=6$ as their fiducial values and identified two populations of satellites in Milky-Way analogues: those that formed before and those that formed after reionisation. The predictions from \galform{} agree remarkably well with data for the satellites of the Milky Way. A more refined model of reionisation, based on analytic considerations for gas cooling and heating, was introduced by \citet{Benitez-Llambay_20}, in which $z_{\rm cut}$ varies with redshift.

\subsection{Tidal disruption of orphan galaxies}
\label{sec:method_des}
A useful feature of \galform{} is its ability to track ``orphan galaxies'' -- galaxies whose haloes or subhaloes fall below the detection limit of 20 DM particles (a fiducial value adopted in \textsc{subfind}). This often happens to small haloes after they fall into more massive haloes. As described by \citet{Simha_17}, once a subhalo becomes unresolved, its galaxy is tagged as an orphan and its subsequent evolution is followed by the position and velocity of the most-bound DM particle in the subhalo. For hydrodynamical simulations, the most-bound particle can also be a star or a black hole particle.

An orphan galaxy can gradually sink to the centre of its host halo because of dynamical friction and merge with the central galaxy. This process has been implemented in \galform{} by introducing the dynamical friction timescale, $T_{\rm df}$, which mainly depends on the orbit of the satellite and the mass of the host halo \citep[see the relevant  equations in][]{Lacey_93, Simha_17}. An orphan galaxy is assumed to merge with the central galaxy if its current dynamical friction time, $T_{\rm df}$, is shorter than the time to the next merger tree timestep.

Alternatively, an orphan galaxy can be destroyed instantly by strong tides when approaching the pericentre. This occurs when the inner matter density of an orphan satellite --- measured within its half stellar mass radius, $r_{\rm h}$ (obtained directly from \galform{}) --- drops below the background density of the host halo. We implement this in post-processing by calculating the tidal radius, $r_{\rm tidal}$, of the orphan galaxy at a distance, $R_{\rm c}$, from the galaxy centre:
\begin{equation}
r_{\rm tidal} = R_{\rm c} \times \left( \frac{M_{\rm sat} (\leq r_{\rm h})}{M_{\rm host} (\leq R_{\rm c})} \right)^\frac{1}{3},
\label{eq:tidal_radius}
\end{equation}
where $M_{\rm host} (\leq R_{\rm c})$ is the sum of stellar particles (when present) and host halo dark matter particles within the distance to the  satellite, $R_{\rm c}$. An orphan satellite is deemed to be fully destroyed if, at any point along its orbit, $r_{\rm tidal}$ is smaller than $r_{\rm h}$. For simplicity, we apply this criterion only to central haloes and neglect any subsequent tidal disruption after a halo has become a subhalo. This leads to a very slight overestimate of the abundance of surviving satellites.

The time interval between simulation snapshots exceeds the crossing time of satellites in the inner halo ($\leq30\kpc$). If the pericentre is reached in between snapshots (which happens in most cases), then the effect of tides will be underestimated if we only use the positions of satellites at the snapshots. To correct for this, we adopted the method of \citet{Richings_21} of integrating the orbits of satellites (with 500 new positions and velocities) in the average potential of the haloes obtained from the two adjacent snapshots. This method can accurately reproduce the orbits of subhaloes even within $10\kpc$ from the centre of the host halo.

Once they become orphans, the inner density of satellite galaxies is uncertain since their underlying dark matter distribution is unknown. We assume that the orphan satellite galaxies retain the inner density profile of their progenitor haloes at the last snapshot before infall, which we fit with a Navarro--Frenk--White (NFW) density profile \citep{Navarro_96, Navarro_97}. Then, the enclosed mass within the half stellar mass radius, $r_{\rm h}$, is given by:
\begin{equation}
M_{\rm sat}(\leq r_{\rm h}) = M_{\rm 200} \frac{\ln(1+r_{\rm h}/r_{\rm s})-r_{\rm h}/(r_{\rm h}+r_{\rm s})}{\ln(1+c)-c/(1+c)},
\label{eq:msat_rh}
\end{equation}
where $M_{\rm 200}$, $c$, and $r_{\rm s}$ are the virial mass, concentration and characteristic radius of the NFW profile. As found by \citet{Springel_08} in the \textsc{aquarius} N-body simulations, subhaloes become more centrally concentrated after infall by a factor of 0.62. This ignores any effects of baryons on the contraction of the halo but, since ultra-faint galaxies are dark matter-dominated, it is reasonable to assume that baryonic effects on the concentration of the halo are negligible.

\subsection{Satellite galaxy selection}
For each \magpie{} halo, we define as satellites all galaxies within $300\kpc$ of the central galaxy. In the hydrodynamical simulations, a galaxy is defined as any halo or subhalo containing at least one gravitationally bound stellar particle, which corresponds to objects of stellar mass greater than ${\sim}1\times10^5\Msun$. This is not a hard cutoff since, once formed, a stellar particle will decrease in mass due to stellar evolution as calculated in the \eagle{} subgrid model. In \galform{}, which can follow galaxy masses down to arbitrarily faint objects (if the simulation has enough DM resolution), we restrict our study to galaxies whose stellar mass is larger than $100\Msun$. The distributions of dark matter and \galform{} satellite galaxies in the three \magpie{} haloes are shown in \reffig{fig:sims}. 

\section{Results}
\label{sec:results}
In this section we present and intercompare  satellite stellar mass functions and radial distributions in simulations using different techniques. We also assess their dependence on numerical resolution. 

\subsection{Satellite stellar mass function}
\begin{figure}
	\plotone{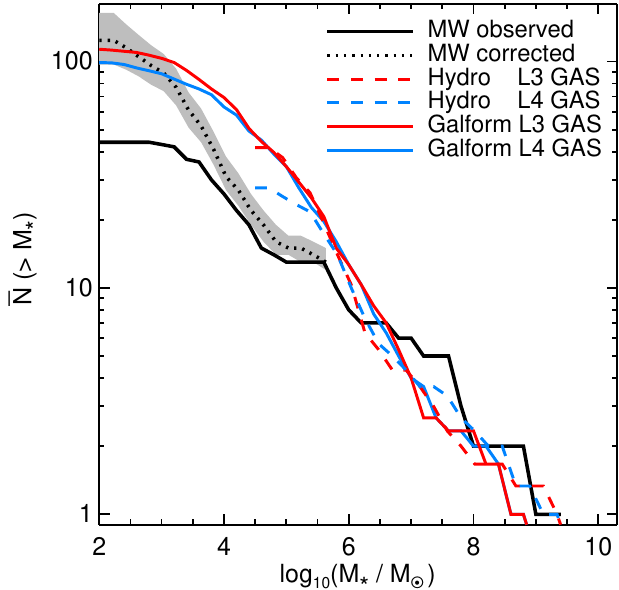}
	\caption{The satellite stellar mass function in the \magpie{} simulations. The figure shows the average number of satellite galaxies per host halo within $300\kpc${}, as a function of stellar mass, $M_{\star}$. The two red lines correspond to our highest resolution simulations, Level 3, and the two blue lines to our coarser simulations, Level 4. The dashed lines correspond to satellite stellar masses measured directly in the hydrodynamical simulations while the solid lines correspond to the stellar masses predicted by \galform{}. The latter are not limited by the mass of a single gas particle and can extend to stellar masses down to considerably lower values. The black solid line shows the observed Milky Way satellite stellar mass function within $300\kpc${}, which is incomplete due to survey footprints and other observational limitations. The dotted black line shows the \citet{Newton_18} incompleteness-corrected Galactic satellite stellar mass function based on the SDSS and DES surveys, with the grey shaded band indicating the uncertainty on the incompleteness correction.}
	\label{fig:sat_res}
\end{figure}
\reffig{fig:sat_res} presents the average satellite stellar mass functions for the \magpie{} hydrodynamical simulations. \hrgas{} contains, on average, 42 resolved satellite galaxies, compared to 28 in \mrgas{}. This  primarily reflects the greater number of satellites with $M_\star \leq 10^6\Msun$ in the former case. The difference arises because haloes in \hrgas{} contain seven times more dark matter particles than in \mrgas{}, making them more resilient to numerical disruption.

This resolution limitation of hydrodynamical simulations can be mitigated by using the semi-analytic model. The solid lines represent results from \galform{} implemented on the merger trees of the hydrodynamical simulations. Despite the different dark matter resolutions in \hrgas{} and \mrgas{}, the \galform{} distributions in both simulations agree well with the higher-resolution hydrodynamical \hrgas{} results for satellite galaxies with stellar masses above the gas resolution threshold, $M_\star \approx 10^5\Msun$. This agreement is non-trivial and serves to validate the model assumptions in both \galform{} and \eagle{}. However, the number of satellites in \mrgas{} is still affected by numerical issues, as illustrated in the figure: \hrgas{} has 113 satellite galaxies, while \mrgas{} has 99 \galform{} galaxies. The ${\sim}14$~per~cent excess in \hrgas{} is mainly due to satellite galaxies with stellar masses below $M_\star = 10^4\Msun$.

\reffig{fig:sat_res} shows that the satellite stellar mass functions
in \magpie{}, both obtained from \galform{} and directly from the
hydrodynamical simulations, agree reasonably well with the Milky Way
satellite stellar mass function, inferred from the compilation of
\citet{McConnachie_12}, for $M_\star > 10^6\Msun$.  Below this
mass, the sample of MW satellites suffers from
incompleteness due to survey geometry and flux-limit
restrictions. These effects can be corrected for, as first shown by
\citet[][see also \citealt{Nadler_20}]{Newton_18}. With this correction, the
total number of satellites with stellar masses down to $M_\star\approx100\Msun$
is very similar in the simulations and in the Milky Way. However, the
simulations produce an excess of satellites at $M_\star\approx10^5\Msun$ and a deficit at 
$M_\star\approx3\times10^7\Msun$.

\begin{figure}
	\plotone{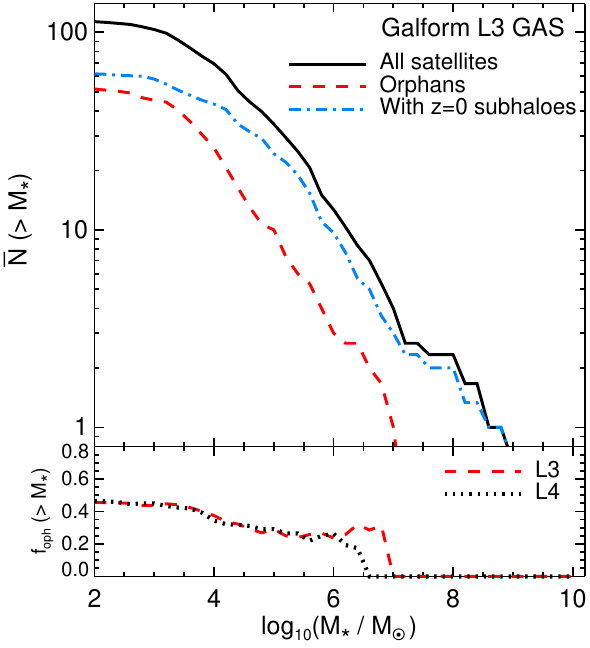}
	\caption{\textit{Top panel:} the satellite stellar mass function calculated using \galform{} in the \hrgas{} simulation. The satellites are split into orphans (red dashed line) and satellites with surviving subhaloes (blue dashed-dotted line). \textit{Bottom panel:} the cumulative fraction of orphans above a given stellar mass in \mrgas{} (black dotted line) and \hrgas{} (red dashed line).
    }
	\label{fig:sat_orphan}
\end{figure}

The contributions to the stellar mass function of surviving and orphan satellites predicted by \galform{} in the \hrgas{} simulation are presented in \reffig{fig:sat_orphan}. Approximately 45~per~cent of the satellite population consists of orphans, with the majority having stellar masses below  $10^6 \Msun$. As illustrated in the bottom panel of the figure, the fraction of orphans decreases slightly with increasing stellar mass and tends to zero above $10^6 \Msun$. This panel also shows that the fraction of orphans in \mrgas{} is approximately the same as in \hrgas{}, indicating that even at Level-4 resolution ($m_{\rm DM}\approx4.5\times10^5\Msunh$), orphans cannot be avoided and must be taken into account even at satellite masses $M_\star\approx10^6\Msun$.

\begin{figure}
	\plotone{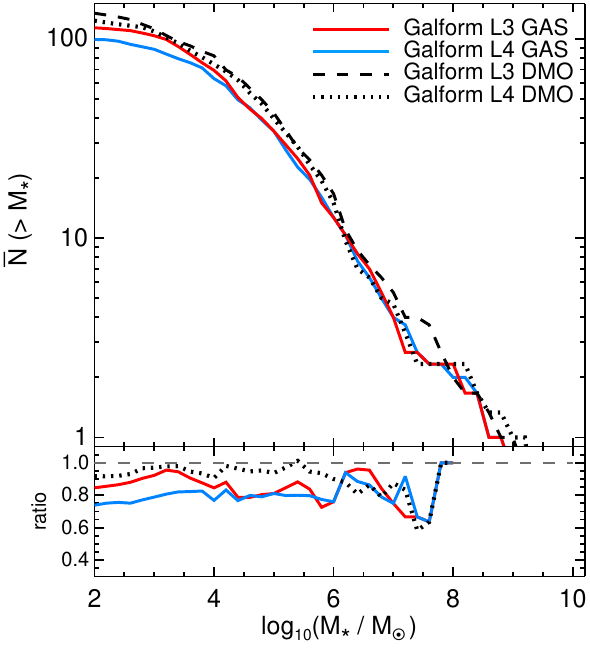}
	\caption{\textit{Top panel:} satellite mass functions from \galform{} in the hydrodynamic and DMO simulations at resolution Levels 3 and 4. \textit{Bottom panel:} ratio of the number of \galform{} satellites  in the various simulations to the number in the Level 3 DMO simulation, which has the most satellites.
	}
	\label{fig:sat_model}
\end{figure}
\reffig{fig:sat_model} shows that the \galform{} satellite stellar
mass functions in the hydrodynamical (\mrgas{}, \hrgas{}) and DMO
(\mrdmo{}, \hrdmo{}) simulations are almost identical, which demonstrates that even the DM
resolution in \mrdmo{} is sufficient to resolve the vast majority of
haloes that can form a galaxy. The agreement between the different
simulations is generally good, but there is a reduction in the number of
faint satellite galaxies of stellar mass $M_\star < 10^6\Msun$ in the
hydrodynamical case. The difference is largest between \mrgas{} and
the DMO simulations. As discussed in \refsec{sec:sims}, this difference
arises from baryonic effects, which include: (i)~the reduction in total 
subhalo mass due to reionisation and supernova feedback at early
times, thereby reducing their baryon content 
\citep{Schaller_15,Sawala_16}; (ii)~stronger tidal stripping due to the
presence of a central galaxy, and the corresponding enhancement of
the central gravitational potential, in the hydrodynamic
simulations. This conclusion is consistent with that of \citet{
  Richings_21}, who, however, considered higher-mass galaxies than in
this study and analysed lower-resolution simulations.

\subsection{Radial distribution of satellite galaxies}
\label{sec:radial}

\subsubsection{Overall radial distribution}
\label{sec:overall_radial}
\begin{figure*}
	\plottwo{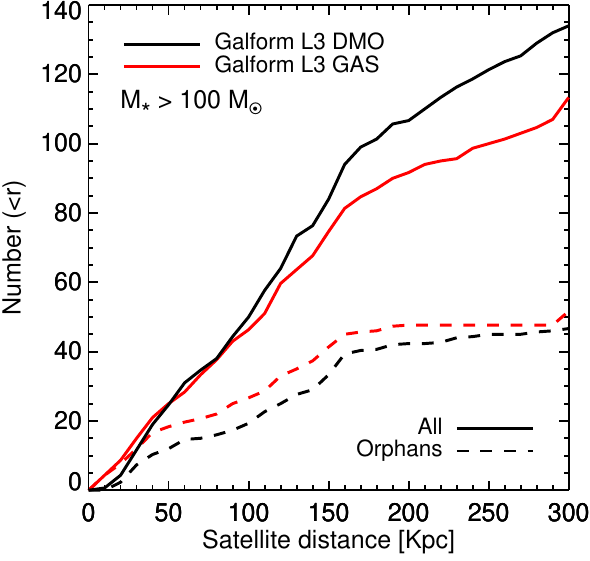}{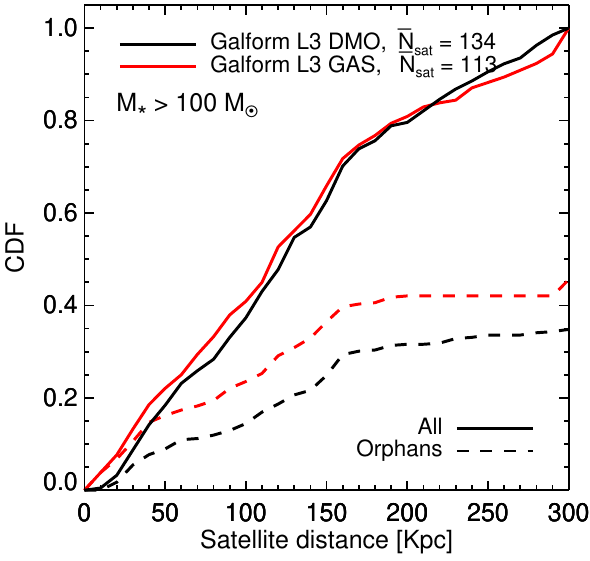}
        \plottwo{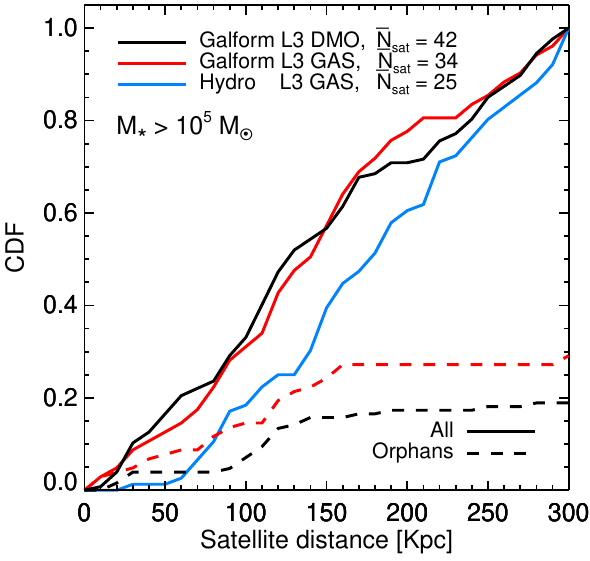}{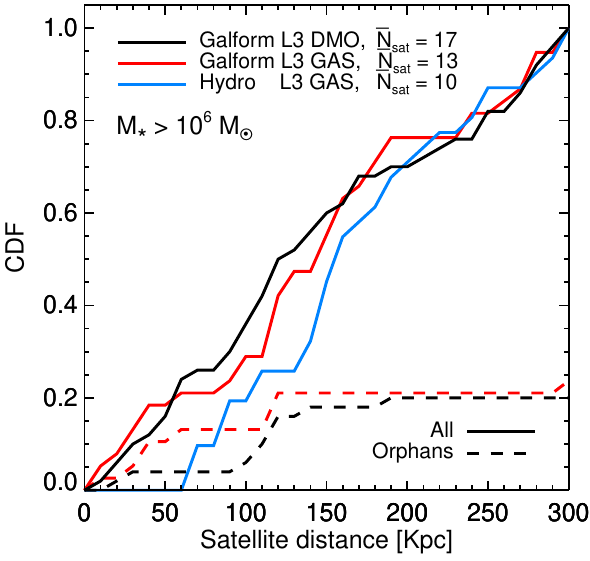}
        \caption{Radial distributions of satellite galaxies in the
          \magpie{} simulations, averaged over the three host haloes.
          \textit{Top-left panel:} cumulative number of \galform{}
          satellites with stellar mass $M_\star \geq 100\Msun$ within
          galactocentric distance $r$, for the \hrgas{} (red) and
          \hrdmo{} (black) runs. Solid lines show the full samples and
          dashed lines the orphan galaxies (satellites whose subhaloes
          have been disrupted below the detection threshold).
          \textit{Top-right panel:} the same distributions normalised to
          the total satellite count of each sample; the mean number of
          satellites per host within $300\kpc$, $\bar{N}_{\rm sat}$, is
          given in the legend. \textit{Bottom-left panel:} normalised
          cumulative distributions of satellites with
          $M_\star \geq 10^5\Msun$, comparing the \galform{} catalogues
          of \hrgas{} (red) and \hrdmo{} (black) with the satellites
          resolved directly in the hydrodynamical \hrgas{} simulation
          (blue). \textit{Bottom-right panel:} same as the bottom-left
          panel, but for the most massive satellites,
          $M_\star \geq 10^6\Msun$. In the bottom panels the dashed
          lines show the orphan contribution to each \galform{} sample,
          normalised to the full sample.
        }
	\label{fig:radii_pdf}
\end{figure*}

\begin{figure*}
    \plottwo{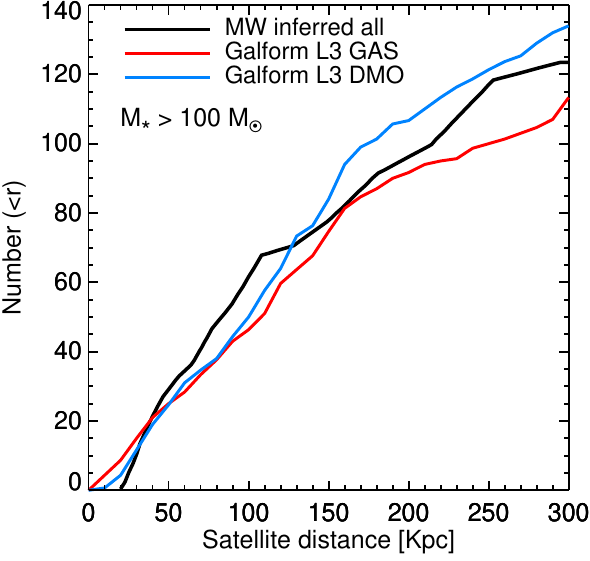}{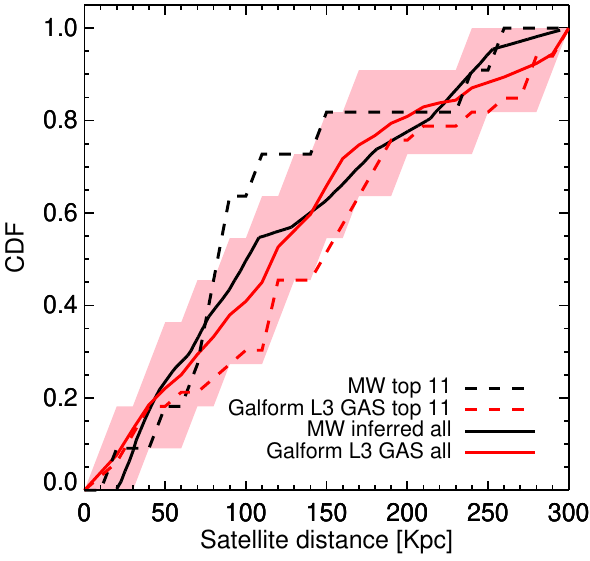}
    \caption{Comparison of the \magpie{} radial distributions with the
      Milky Way satellite system. \textit{Left panel:} cumulative number
      of satellites with $M_\star \geq 100\Msun$ as a function of
      galactocentric distance for the \galform{} catalogues of the
      \hrgas{} (red) and \hrdmo{} (blue) simulations, compared with the
      incompleteness-corrected Milky Way satellite population of
      \citet{Newton_18} (black). \textit{Right panel:} normalised
      cumulative distributions. Solid lines show the full samples for
      the Milky Way (incompleteness-corrected; black) and for
      \magpie{} \hrgas{} (red); dashed lines show the eleven most
      massive satellites of the Milky Way (the classical satellites;
      black) and of the \magpie{} hosts (red). The pink shaded band shows the
      16th--84th percentile range of the top-11 curve, obtained by
      resampling eleven satellites from the full \magpie{} population
      1000 times. 
    }
    \label{fig:radii_obs}
\end{figure*}

The spatial distribution of satellite galaxies encodes information
about the assembly history of the host halo and about the dynamical
processes --- accretion, tidal stripping and dynamical friction ---
that shape the surviving population. In the top-left panel of
\reffig{fig:radii_pdf} we compare the stacked cumulative radial
distributions of \galform{} satellites with stellar mass
$M_\star \geq 100\Msun$ in the \hrgas{} and \hrdmo{} simulations. The
DMO realisation contains a substantially larger population, with
$\bar{N}_{\rm sat}=134$ satellites per host within $300\kpc$, compared
to $\bar{N}_{\rm sat}=113$ in \hrgas{}. This ${\sim}16$~per~cent deficit
is due to the suppression of faint satellite
formation by reionisation and baryonic feedback discussed in
\refsec{sec:results} (see \reffig{fig:sat_model}).

The deficit is not distributed uniformly with radius. Within
${\sim}100\kpc$ the two runs contain nearly identical numbers of
satellites (${\approx}55$ per host), and almost all of the difference
accumulates at larger radii: between $150$ and $300\kpc$ the DMO run
hosts ${\sim}1.6$ times as many satellites as \hrgas{}. The similarity
of the inner populations is noteworthy, because subhalo destruction is
most efficient in the inner halo: it indicates that the satellites
destroyed by the enhanced tidal field of the baryonic central galaxy in
the hydrodynamical run \citep{Richings_21} are retained in the
\galform{} catalogue as orphan galaxies, which continue to populate the
inner halo (\refsec{sec:orphan_radial}).

When the two distributions are normalised by their respective totals
(top-right panel of \reffig{fig:radii_pdf}), their shapes are remarkably
similar: the half-number radius is $R_{50}\approx115\kpc$ in \hrgas{}
and $R_{50}\approx125\kpc$ in \hrdmo{}, a difference of
${\lesssim}10$~per~cent. Baryonic physics therefore acts primarily as a
multiplicative suppression of the satellite abundance, with only a
modest effect on the shape of the radial profile, which continues to
trace, to first approximation, the mass distribution of the host halo
\citep{Springel_08}.

\subsubsection{Orphan versus non-orphan radial distributions}
\label{sec:orphan_radial}

A key difference between the hydrodynamical and DMO simulations emerges
when the satellite population is decomposed into orphan galaxies ---
whose subhaloes have been disrupted below the detection threshold ---
and satellites that retain a surviving subhalo at $z=0$. In \hrgas{},
${\approx}49$ of the $113$ satellites per host are orphans,
corresponding to an orphan fraction $f_{\rm oph}\approx0.44$; in
\hrdmo{} the corresponding numbers are ${\approx}46$ of $134$, or
$f_{\rm oph}\approx0.34$ (dashed lines in the top panels of
\reffig{fig:radii_pdf}). The higher orphan fraction in the
hydrodynamical run reflects the enhanced subhalo disruption caused by
the central galaxy: the deeper potential well and the stellar disc
strip and dissolve subhaloes more efficiently, so that a larger fraction
of satellite galaxies persist only as orphan tracers in the \galform{}
model \citep{Richings_21, Garrison-Kimmel_19}.

The orphan population is also more centrally concentrated than the
population of satellites with surviving subhaloes. In both runs the
orphan counts essentially saturate at ${\sim}200\kpc$ ---
${\sim}90$~per~cent of all orphans lie within this radius --- whereas
satellites with surviving subhaloes continue to accumulate out to the
edge of the sample at $300\kpc$ (top-left panel of
\reffig{fig:radii_pdf}). The differential orphan fraction is therefore
highest in the inner halo, where roughly half of the satellites within
${\sim}100\kpc$ are orphans, and declines to ${\sim}30$~per~cent beyond
${\sim}200\kpc$. This is the expected signature of tidal disruption:
subhaloes on orbits that penetrate the inner halo are preferentially
stripped and dissolved, leaving behind centrally concentrated orphan
galaxies, while the surviving subhaloes are biased towards wider, less
disruptive orbits \citep{Garrison-Kimmel_19}. An important implication
is that faint satellites detected in the inner Milky Way may be a
dynamically distinct population, enriched in heavily stripped,
dark-matter-deficient systems.

We note that the orphan fraction in \hrgas{} is higher than the
$f_{\rm oph}\approx0.3$ inferred for comparably massive satellites in
the dark-matter-only Symphony simulations \citep{Nadler_20}, consistent
with the expectation that hydrodynamical runs destroy subhaloes more
efficiently than their DMO counterparts. \citet{Santos-Santos_25} have
recently cautioned that standard semi-analytic treatments, applied to DMO simulations, can
overestimate orphan abundances because the enhanced potential of the
central galaxy is not taken into account when calculating orphan orbits; our post-processing
disruption model acts directly in the hydrodynamical potential
(\refsec{sec:method_des}) and therefore bypasses this concern.

\subsubsection{Mass dependence of the radial distribution}
\label{sec:mass_radial}

The bottom panels of \reffig{fig:radii_pdf} show how the radial
distribution depends on satellite stellar mass. For
$M_\star\geq10^5\Msun$ (bottom-left panel) the \galform{} samples shrink
to $\bar{N}_{\rm sat}=34$ in \hrgas{} and $42$ in \hrdmo{}, with orphan
fractions $f_{\rm oph}\approx0.28$ and ${\approx}0.19$, respectively.
For the most massive satellites, $M_\star\geq10^6\Msun$ (bottom-right
panel), the samples contain $\bar{N}_{\rm sat}=13$ (\hrgas{}) and $17$
(\hrdmo{}) objects, of which only ${\approx}20$~per~cent are orphans.
The declining orphan fraction with increasing mass mirrors the trend
seen in the stellar mass function (\reffig{fig:sat_orphan}) and is
physically intuitive: massive satellites reside in deeper potential
wells and are far more resistant to tidal stripping, so they retain
their subhaloes unless they experience exceptionally disruptive
encounters. Their radial distributions are correspondingly similar in
\hrgas{} and \hrdmo{}, with $R_{50}\approx110$--$140\kpc$ for all three
samples shown in the bottom-right panel.

The bottom panels also show, in blue, the satellites resolved directly
in the hydrodynamical \hrgas{} simulation. Two features stand out.
First, the resolved sample is smaller than the \galform{} one at the
same stellar mass threshold: $\bar{N}_{\rm sat}=25$ versus $34$ for
$M_\star\geq10^5\Msun$, and $10$ versus $13$ for $M_\star\geq10^6\Msun$.
Remarkably, the shortfall matches the number of orphans in the
\galform{} catalogue at the same threshold (${\approx}9$ and
${\approx}3$ objects, respectively): the resolved hydrodynamical sample
plus the \galform{} orphans approximately reproduces the full
\galform{} population. The galaxies whose subhaloes are destroyed in
the hydrodynamical simulation are therefore precisely those that
\galform{} recovers as orphans, and this near-exact bookkeeping is a
non-trivial validation of the hybrid approach.

Secondly, the resolved hydrodynamical satellites are systematically
less concentrated than the full \galform{} population. For
$M_\star\geq10^5\Msun$, the half-number radius of the resolved sample is
$R_{50}\approx165\kpc$, compared to ${\approx}115$--$125\kpc$ for the
\galform{} samples, and the resolved distribution contains almost no
objects within ${\sim}60\kpc$. This is the expected consequence of
preferential tidal disruption: satellites on radial orbits that
penetrate the inner halo are destroyed first
\citep{Garrison-Kimmel_19, Richings_21}, so the resolved survivors are
biased towards wide, weakly disturbed orbits, while the dissolved
progenitors persist in the \galform{} catalogue as centrally
concentrated orphans. Hydrodynamical simulations alone therefore
\emph{underestimate} the satellite density of the inner halo
(${\lesssim}150\kpc$), and an orphan prescription such as ours is
essential to recover the full radial distribution. We caution that part
of the inner deficit of the resolved sample may also be numerical in
origin: at $M_\star\gtrsim10^5\Msun$ the satellites contain only a
handful of star particles, and some objects may be lost through
over-merging rather than physical disruption.

\subsubsection{Comparison with observations and other simulations}
\label{sec:radial_obs}

\reffig{fig:radii_obs} compares the \magpie{} radial distributions
directly with the Milky Way satellite system. In the left panel, the
incompleteness-corrected cumulative distribution of Milky Way satellites
\citep{Newton_18} lies between the \galform{} \hrgas{} and \hrdmo{} predictions at
essentially all radii, reaching ${\approx}120$ satellites at $300\kpc$,
bracketed by the \hrgas{} ($\bar{N}_{\rm sat}=113$) and \hrdmo{}
($\bar{N}_{\rm sat}=134$) values. Given the substantial system-to-system
variance of satellite populations \citep[e.g.][]{Mao_24}, this agreement
in both normalisation and shape is a non-trivial success of the hybrid
hydrodynamical+\galform{} framework.

The normalised distributions (right panel of \reffig{fig:radii_obs})
nevertheless reveal an interesting dependence on satellite mass. For the
full samples, the Milky Way profile is only mildly more concentrated
than that of \hrgas{}: the incompleteness-corrected half-number radius
is $R_{50}\approx110\kpc$ for the Milky Way, compared to
${\approx}125\kpc$ for \magpie{}. The difference is stronger for the
most massive satellites: the eleven classical Milky Way satellites have
$R_{50}\approx90\kpc$ --- eight of them lie within
${\approx}140\kpc$ --- whereas the eleven most massive \magpie{}
satellites have $R_{50}\approx160\kpc$, a factor of ${\sim}2$ larger.
The classical Milky Way satellites are thus unusually concentrated even
relative to analogues that were selected to host eleven luminous
satellites within $300\kpc$ \citep{Shao_21}.

\vspace{0.3em}
\noindent\textbf{Comparison to MW satellite population.}---
The concentration of
the Milky Way system is even more extreme for the observed
(uncorrected) satellite population, whose present-day half-number radius
is $R_{50}\approx71\kpc$ \citep{Patel_24}. \citet{Patel_24} integrated
the orbits of the known satellites in a joint Milky Way+LMC potential
and found that the radial profile has become increasingly concentrated
over the past ${\sim}2$~Gyr, as the LMC sank deeper into the halo and
dragged its own satellite population inward. The present-day Milky Way
profile is more concentrated than those of simulated Milky Way-mass
hosts, but just outside the ${\sim}1\sigma$ band at all epochs probed, with some overlap only ${\sim}2$~Gyr ago,
prior to the LMC's infall. Each of our \magpie{} systems hosts an
LMC-mass satellite, but at a range of orbital phases; companions
accreted earlier have had time to phase-mix, and their associated
populations no longer appear anomalously concentrated. We return to the
role of LMC-mass companions in \refsec{sec:lmc}.

\vspace{0.3em}
\noindent\textbf{Comparison with the SAGA survey.}--- The SAGA Survey
\citep{Geha_17, Mao_21, Mao_24} provides the largest homogeneous sample
of satellite systems around Milky Way-mass galaxies in the local
Universe, with 101 systems in its latest census. The average SAGA
satellite radial distribution is considerably more extended than the
Milky Way's and is in good agreement with our \magpie{} profiles; the
Milky Way lies among the ${\sim}25$~per~cent most concentrated systems
of the SAGA sample \citep{Mao_24}. \citet{Samuel_20} similarly found,
for the FIRE-2 Latte and ELVIS suites, that simulated satellite
distributions around Milky Way analogues are more extended than the
Milky Way's, and also more extended than a projected NFW profile with
concentration $c=10$. The convergence between \magpie{}, SAGA and other
simulations indicates that our systems capture the \emph{typical}
radial distribution around Milky Way-mass hosts, while the Milky Way
itself is atypical, most plausibly because of the recent infall of the
LMC.

\vspace{0.3em}
\noindent\textbf{Comparison with other cosmological simulations.}---
Among hydrodynamical simulations, the high-resolution \auriga{}
\textsc{Level-2} run of \citet{Grand_21} produces a more concentrated
satellite radial distribution than lower-resolution counterparts,
suggesting that increased resolution captures additional faint
satellites on tighter orbits; this is qualitatively consistent with the
mild resolution trend between our \mrgas{} and \hrgas{} runs
(\reffig{fig:sat_res}). In TNG50, \citet{Engler_21, Engler_23} find
substantial host-to-host scatter in the radial distributions of Milky
Way analogues, broadly consistent with both SAGA and our results, though
TNG50 produces slightly fewer faint satellites than \magpie{} at
$M_\star<10^5\Msun$, possibly reflecting differences between the
\eagle{} and IllustrisTNG feedback implementations. The FIRE-2
simulations \citep{Garrison-Kimmel_19, Samuel_20} produce somewhat more
extended distributions than \magpie{}, which \citet{Samuel_20} attribute
to stronger feedback and more efficient tidal disruption depleting the
inner-halo population. Our results sit between these extremes,
reflecting the known variation in baryonic feedback strength across
simulation suites.

\vspace{0.3em}
\noindent\textbf{Physical interpretation.}--- Taken together, these
comparisons yield a coherent picture. Baryonic effects --- reionisation
and supernova feedback suppressing galaxy formation in low-mass haloes, and tidal
stripping by the central galaxy --- reduce the total satellite abundance
by ${\sim}16$~per~cent but leave the \emph{shape} of the normalised
radial distribution nearly unchanged (\refsec{sec:overall_radial}).
Tidal disruption preferentially removes satellites from the inner halo
and transfers them to the orphan population, so that accounting for
orphans is essential when comparing simulated and observed inner-halo
populations (\refsec{sec:orphan_radial}). The Milky Way's anomalously
concentrated massive satellites are best explained by the recent infall
of the LMC, and cosmological samples without a present-day LMC-mass
counterpart will systematically underpredict the inner-halo concentration
relative to the Milky Way. This underlines the importance of matching
the full set of Milky Way properties --- including a Magellanic-like
companion near first pericentre --- when extracting Milky Way
analogues from simulations \citep{Nadler_20, Santos-Santos_21, Patel_24}.


\section{Discussion}
\label{sec:discussion}

\subsection{The effect of baryons}
\label{sec:baryons}

Our analysis demonstrates that baryonic processes significantly influence the
abundance and spatial distribution of faint satellite galaxies around Milky Way
analogues. The primary findings --- that hydrodynamical simulations produce
${\sim}15$--$30$~per~cent fewer satellites than their DMO counterparts, with the
discrepancy largest at $M_\star \lesssim 10^6 \Msun$ --- are consistent with
a growing body of independent theoretical work. The effect and its physical origin were first recognised by \citet{Sawala_16} who showed that
the APOSTLE hydrodynamical simulations, which employ the same \eagle{} subgrid
physics as \magpie{}, successfully resolve the ``missing satellites''
problem by incorporating baryonic feedback and reionisation. In their analysis,
the suppression of dwarf galaxy formation is most pronounced for stellar masses
$M_\star < 10^6 \Msun$, in excellent agreement with our
\reffig{fig:sat_res}. Similarly, \citet{Garrison-Kimmel_19} demonstrated that
the FIRE-2 simulations (Latte and ELVIS suites) reproduce the observed Milky
Way satellite luminosity function without fine-tuning, with ram-pressure
stripping identified as the dominant quenching mechanism
\citep{Simpson_18, Engler_23}. The consensus is that there is no
fundamental ``missing satellites'' crisis in \lcdm{} for the classical
population: once baryonic physics is properly included, the predicted
satellite abundance is consistent with observations
\citep{Sawala_16, Garrison-Kimmel_19}, although \citet{Sales_22} caution
that tensions re-emerge once the satellites brought in by massive
companions such as the LMC are included in the census (see
\refsec{sec:lmc}).

The magnitude of baryonic suppression we find --- approximately a factor of two
reduction in satellite numbers at $M_\star \sim 10^5 \Msun$ when comparing
\hrgas{} to \hrdmo{} --- aligns quantitatively with the results of
\citet{Richings_21}, who analysed the APOSTLE simulations and found that
roughly half of the subhaloes destroyed in hydrodynamical simulations survive
in DMO counterparts. However, our \magpie{} simulations achieve 
higher dark matter resolution ($m_{\rm DM} \sim 6 \times 10^4 \Msunh$ in
\hrgas{}), allowing us to probe the satellite mass function to lower stellar
masses. Combined with \galform{}, this enhanced resolution reveals that the
baryonic suppression persists to $M_\star \sim 100 \Msun$, a regime
inaccessible to the hydrodynamical simulations alone. At
these ultra-faint masses, the balance between reionisation suppression,
supernova feedback and tidal stripping shapes a population of satellites that
is almost entirely absent in DMO simulations. Such satellites are beyond the
reach of current observations but may be detectable by future surveys such as
LSST and Roman.

The agreement between our \galform{} predictions and the high-resolution
hydrodynamical results (\reffig{fig:sat_res}) validates the semi-analytic
approach for modelling faint satellites, as previously demonstrated by
\citet{Newton_18} and \citet{Bose_20}. Nevertheless, \citet{Santos-Santos_25}
have cautioned that orphan galaxies in \galform{} may be overabundant in
hydrodynamical relative to DMO simulations, because the enhanced gravitational
potential of the central galaxy is not fully accounted for in the standard
orphan treatment. Our hybrid approach mitigates this concern by directly
implementing tidal disruption of orphans in the hydrodynamical potential
(\refsec{sec:method_des}), yielding orphan fractions in reasonable agreement
with independent estimates from the Symphony simulations \citep{Nadler_20}.
However, the uncertainties in orphan modelling remain significant, particularly
for the innermost satellites where the tidal field is strongest and the
dynamical friction timescales are shortest. Improved treatments that
self-consistently track orphan orbits in time-varying potentials will be
essential for refining predictions for the ultra-faint inner-halo population \citep{Errani_21}.

An interesting secondary result is the relative unimportance of resolution
effects compared to baryonic effects at the mass scales probed by our
simulations. The difference between \mrdmo{} and \hrdmo{} is minor
($\lesssim 5$~per~cent in total satellite counts), while the difference
between \hrgas{} and \hrdmo{} is several times larger. This indicates
that, for satellites with $M_\star \gtrsim 10^4 \Msun$, baryonic physics is
the dominant source of uncertainty, not numerical resolution. However, this
statement should not be interpreted as diminishing the value of high-resolution
simulations. \citet{Grand_21} showed that \auriga{} \textsc{Level-2} runs
(with $m_{\rm gas} \sim 800 \Msun$) reveal a substantially more concentrated
radial distribution and a higher abundance of extremely faint satellites than
lower-resolution counterparts. These ultra-faint objects, which lie below the
gas resolution of \magpie{}, are likely to be the next frontier in the
observational--theoretical comparison of satellite systems. Our \galform{}-based
hybrid method provides a practical pathway to extend predictions below the gas
resolution threshold, but the accuracy of these predictions depends on the
fidelity of the semi-analytic treatment of star formation and feedback in the
faintest haloes \citep{Benitez-Llambay_20}.

\subsection{The role of LMC-mass satellites}
\label{sec:lmc}

The presence of an LMC-mass satellite in all three of our \magpie{} systems provides a valuable, albeit limited, sample for assessing the impact
of massive satellite companions on the overall satellite population.
\citet{Nadler_20} used the Symphony zoom-in simulations to demonstrate that LMC
analogues with subhalo-to-host mass ratios $> 0.1$ enhance the inner radial
distribution of satellites and introduce significant spatial anisotropy. We
find consistent behaviour in our \magpie{} systems: the LMC-like satellite
contributes $5$--$8$ additional companions within $300\kpc$, comparable to the
$4.8 \pm 1.7$ LMC-associated satellites inferred observationally by
\citet{Nadler_20} from Milky Way data. This correspondence suggests that our
simulation selection criteria, which explicitly required a
planar satellite configuration resembling the Milky Way's classical dwarfs
(\refsec{sec:sample}), have successfully identified systems that share
important dynamical properties with the real Milky Way.

The dynamical influence of the LMC extends beyond simple satellite counting.
\citet{Patel_24} showed that the LMC's gravitational pull induces significant
evolution in the Milky Way's radial profile over the past $2$~Gyr, with
$R_{50}$ decreasing from ${\sim}112\kpc$ to ${\sim}71\kpc$ as the LMC sinks
deeper into the halo. Our \magpie{} systems, which include LMC analogues at
various orbital phases, exhibit qualitatively similar trends: hosts with more
recently accreted LMC-mass satellites display more concentrated radial
distributions, while those with longer-established massive companions show more
extended profiles. This suggests that the \emph{timing} of LMC infall is a
critical factor in determining the present-day satellite spatial distribution.
Systems that experienced a recent major satellite accretion will appear
anomalously concentrated when compared to the cosmological average, precisely as
observed for the Milky Way relative to the SAGA sample \citep{Mao_24}.

The LMC also explains several peculiarities of the Milky Way satellite system
that are not captured by the average cosmological simulation. These include the so-called 
Vast Polar Structure \citep[VPOS;][]{Pawlowski_13}, the coherent orbital poles
of classical dwarfs \citep{Shao_21}, and the spatial anisotropy of recently
discovered ultra-faint dwarfs \citep{Nadler_20}. All three of our \magpie{}
systems exhibit LMC-like satellites with associated companion populations that
populate a flattened, rotating configuration resembling the observed VPOS.
While the cosmological significance of satellite planes remains debated, our
results support the emerging consensus that the Milky Way's satellite system is
shaped by a combination of standard hierarchical accretion and the recent major
infall of the Magellanic system.

\citet{Santos-Santos_21} used dark-matter-only simulations to show that
LMC-mass satellites typically bring $4$--$6$ companion subhaloes into their
host haloes, a prediction that is corroborated by our hydrodynamical results.
However, baryonic effects modify the survival rates of these companions: in our
\hrgas{} simulations, roughly $30$~per~cent of the LMC-associated companions
are classified as orphans at $z=0$, compared to only $15$~per~cent in the DMO
counterparts. This enhanced tidal disruption of LMC companions in the
hydrodynamical case reflects their passage through the combined tidal field of
both the central galaxy and the LMC itself. The Magellanic Stream and the
stripped stellar debris detected around the LMC provide direct observational
evidence that this process is ongoing in the Milky Way.

The broader cosmological context is illuminated by the SAGA survey, which finds
that approximately $30$~per~cent of MW-mass hosts harbour an LMC-mass
satellite ($M_\star > 10^9 \Msun$) within $300\kpc$ \citep{Mao_24}, as originally predicted by \citet{Benson_02} using \galform{}. The M31
system, with its massive companions M33 and NGC~205, represents another example
of a host with multiple large satellites. Our \magpie{} sample of three systems
is too small to provide robust statistical constraints on the LMC-hosting
fraction, but the qualitative agreement with SAGA and the detailed dynamical
match with the Milky Way suggest that our selection strategy has successfully
identified representative systems. Future simulations with larger samples of
LMC-hosting analogues will be essential for quantifying the full range of
satellite system morphologies that result from major companion accretion.

Finally, it is important to emphasise that the Milky Way's LMC is not merely a
static tracer of the halo potential but an active dynamical participant that
continues to reshape the orbital structure of the inner satellite population.
\citet{Erkal_20} showed that the LMC induces significant perturbations in the
orbits of even the classical dwarfs, shifting their apocentres and causing 
their orbital planes to precess. Our \galform{} implementation does not currently account
for these time-dependent perturbations in the orphan tracking algorithm, which
may introduce systematic errors in the predicted radial distribution of the
innermost satellites. Incorporating a live LMC potential into the orphan model
is a priority for future improvements.


\section{Conclusions}
\label{sec:conclusions}

We have presented a comprehensive analysis of the satellite galaxy populations
around Milky Way analogues using the \magpie{} project, a suite of high-resolution
hydrodynamical zoom-in simulations combined with the Durham semi-analytic model
\galform{}. Our main conclusions are as follows:

\begin{enumerate}

\item \textbf{Baryonic effects dominate the faint satellite abundance.} The
satellite stellar mass functions in our hydrodynamical simulations (\hrgas{} and
\mrgas{}) show excellent agreement with \galform{} predictions and with the
observed Milky Way satellite population for $M_\star \gtrsim 10^5 \Msun$.
Below this threshold, hydrodynamical simulations under-resolve the faintest
objects, but \galform{} successfully extends the predictions to $M_\star \sim
100 \Msun$, validating the hybrid approach. Baryonic effects reduce the total
satellite abundance by $15$--$30$~per~cent relative to DMO, primarily through
reionisation suppression and enhanced tidal stripping by the central galaxy.

\item \textbf{The radial distribution shape is robust to baryonic physics, but
the Milky Way's brightest satellites are outliers.} Normalised by total
satellite counts, the radial distributions in \hrgas{} and \hrdmo{} are
remarkably similar in shape, with half-number radii
$R_{50} \approx 115$--$125\kpc$. The incompleteness-corrected Milky Way
distribution is only mildly more concentrated ($R_{50} \approx 110\kpc$) and
is bracketed by our hydrodynamical and DMO predictions in cumulative number
at $300\kpc$. In contrast, the eleven classical Milky Way satellites are far
more concentrated ($R_{50} \approx 90\kpc$) than their \magpie{} counterparts
($R_{50} \approx 160\kpc$). This anomaly is best explained by the recent
(${\sim}2$~Gyr) infall of the LMC, which has dragged companion satellites into
the inner halo and dynamically compressed the radial profile
\citep{Patel_24}. The typical simulated distribution agrees well with the
SAGA survey average, among which the Milky Way ranks in the most concentrated
quartile.

\item \textbf{Orphan galaxies constitute a major, centrally concentrated
fraction of the satellite population.} Approximately $44$~per~cent of
satellites in \hrgas{} are orphans (galaxies whose subhaloes have been
tidally disrupted below the detection threshold), compared to
${\sim}34$~per~cent in \hrdmo{}. Orphans are more centrally concentrated
than satellites with surviving subhaloes: ${\sim}90$~per~cent of them lie
within $200\kpc$, and they make up roughly half of the satellite population
within ${\sim}100\kpc$. Resolved hydrodynamical samples therefore miss a
centrally concentrated population --- the resolved satellites plus the
\galform{} orphans approximately reproduce the full \galform{} radial
distribution. The orphan fraction decreases with increasing stellar mass,
from ${\sim}50$~per~cent at $M_\star \sim 10^4 \Msun$ to
${\sim}20$~per~cent at $M_\star \sim 10^6 \Msun$. Our direct implementation
of tidal disruption in the hydrodynamical potential yields orphan fractions
consistent with independent estimates from Symphony simulations, but
uncertainties remain for the innermost objects where dynamical friction
timescales are shortest.

\item \textbf{The LMC has a decisive impact on satellite system morphology.} The
three \magpie{} systems hosting LMC-mass satellites contain $5$--$8$ additional
companions within $300\kpc$, consistent with observational inferences for the
Milky Way. These companions populate flattened, co-rotating configurations that
resemble the observed Vast Polar Structure. The timing of LMC infall is a
critical factor: hosts with recently accreted massive companions exhibit more
concentrated radial distributions, explaining why the Milky Way differs from
the average SAGA host.

\item \textbf{Resolution effects are subdominant to baryonic effects at
$M_\star \gtrsim 10^4 \Msun$, but higher resolution remains essential.} The
difference between \textsc{Level-3} and \textsc{Level-4} DMO simulations is
minor ($\lesssim 5$~per~cent), whereas the hydrodynamical--DMO difference is an
order of magnitude larger. Nevertheless, the \auriga{} \textsc{Level-2} results
of \citet{Grand_21} demonstrate that ultra-high resolution ($m_{\rm gas}
\sim 800 \Msun$) reveals additional faint satellites on tighter orbits,
suggesting that our current resolution may still underestimate the true
inner-halo concentration.

\end{enumerate}

Looking ahead, the synergy between high-resolution simulations and forthcoming
observational campaigns will be critical for resolving the remaining
uncertainties. The Vera C.~Rubin Observatory's Legacy Survey of Space and Time
(LSST) is expected to discover hundreds of new ultra-faint dwarfs around the
Milky Way, providing stringent tests of the predicted satellite abundance at
$M_\star \lesssim 10^4 \Msun$. The Nancy Grace Roman Space Telescope will
extend these searches to the outer halo and to nearby MW analogues, enabling
direct comparison with the SAGA statistical sample. The newly released fourth 
\textit{Gaia} data release \citep[DR4;][]{Gaia_mission_16}, covering 5.5~yr of 
observations, provides improved proper motions for the known satellites and new 
all-sky catalogues of RR Lyrae and Cepheid variable stars \citep{Ripepi_26}, 
whose well-calibrated distances can uncover faint dwarf galaxies and stellar 
streams that remain hidden in star-count surveys. On the theoretical side,
larger ensembles of LMC-hosting zoom-in simulations are needed to quantify the
full range of satellite system morphologies and to refine the treatment of
orphan galaxies in time-varying tidal fields. Our hybrid approach --- combining
the physical fidelity of hydrodynamical simulations with the dynamic range of
semi-analytic models --- provides a versatile framework for these future
investigations, bridging the gap between the ultra-faint threshold of current
observations and the cosmological predictions of \lcdm{}.


\section*{Acknowledgements}
\label{sec:ack}

We are especially grateful to Marius Cautun and Alejandro Ben\'itez-Llambay for their
major contributions to
the early stages of this project, including the development of the
\galform{} model and the production of the \magpie{} simulations, as well as
for valuable discussions on tidal disruption modelling. We also thank the
\eagle{} and \galform{} teams for making their codes and data publicly
available. This work is supported by the National Natural Science Foundation
of China (NSFC; grants Nos. 12588202, 12273053 and 12425303), the National Key Research and Development
Program of China (No. 2024YFA1611902), the CAS Project for Young
Scientists in Basic Research (No. YSBR-062), the Strategic Priority Research
Program of the Chinese Academy of Sciences (No. XDB1160102), the science
research grants from the China Manned Space Project (No. CMS-CSST-2025-A11),
and the International Centre of Supernovae (ICESUN), Yunnan Key Laboratory of
Supernova Research (No. 202505AV340004).
CSF acknowledges support from the European Research
Council through Advanced Investigator Grant DMIDAS (GA 786910). This work used
the DiRAC@Durham facility managed by the Institute for Computational Cosmology
on behalf of the STFC DiRAC HPC Facility (\url{www.dirac.ac.uk}). The equipment
was funded by BEIS capital funding via STFC capital grants ST/K00042X/1,
ST/P002293/1, ST/R002371/1 and ST/S002502/1, Durham University and STFC
operations grant ST/R000832/1. DiRAC is part of the National e-Infrastructure.


\section*{Data Availability}
\label{sec:data}

The \magpie{} simulation data and the satellite catalogues generated for this work are available
from the corresponding author upon reasonable request.

\bibliographystyle{mnras}
\bibliography{magpie}

\bsp	
\label{lastpage}
\end{document}